\documentclass[twocolumn,twocolappendix]{aastex702}

\usepackage{amsmath}
\usepackage{graphicx}
\usepackage{bm}

\newcommand{\gdr}[1]{\textit{Gaia}~DR#1}
\newcommand{\muasyr}{$\mu$as\,yr$^{-1}$}
\newcommand{\masyr}{mas\,yr$^{-1}$}
\newcommand{\kms}{km\,s$^{-1}$}

\newcommand{\vv}{\mathbf{v}}
\newcommand{\vmu}{\boldsymbol{\mu}}
\newcommand{\Rtt}{R_{26}}
\newcommand{\newtext}[1]{{\color{black}#1}} 

\shorttitle{Secular parallax from resolved stars}
\shortauthors{Zhang \& Wechsler}

\submitjournal{ApJ}

\begin{document}

\title{
Secular Parallax beyond the Local Group from Resolved Stars in \gdr{4}}

\author[orcid=0000-0002-5596-198X,gname=Tianqing,sname=Zhang]{Tianqing Zhang}
\affiliation{Kavli Institute for Particle Astrophysics and Cosmology (KIPAC), Stanford University, Stanford, CA 94305, USA}
\affiliation{SLAC National Accelerator Laboratory, 2575 Sand Hill Road, Menlo Park, CA 94025, USA}
\email[show]{tqzhang@stanford.edu}
\correspondingauthor{Tianqing Zhang}

\author[orcid=0000-0003-2229-011X,gname=Risa,sname=Wechsler]{Risa H. Wechsler}
\affiliation{Kavli Institute for Particle Astrophysics and Cosmology (KIPAC), Stanford University, Stanford, CA 94305, USA}
\affiliation{SLAC National Accelerator Laboratory, 2575 Sand Hill Road, Menlo Park, CA 94025, USA}
\affiliation{Department of Physics, Stanford University, Stanford, CA 94305, USA}
\email{rwechsler@stanford.edu}

\begin{abstract}
The Sun's motion relative to distant matter makes galaxies appear to drift across the sky in a dipole pattern whose amplitude falls inversely with distance. This secular parallax offers a geometric measurement of our velocity relative to distant matter. It has not been detected beyond the Local Group, because the signal is small and galaxy nuclei are extended sources with poor astrometry. Here, we instead use the brightest stars of nearby galaxies, which are point sources that move with their host. From 1,183 candidates we select 80 galaxies at 1.96--11.1\,Mpc, separate their stars from the Milky Way foreground with a mixture model, and measure their proper motions from 13,041 member stars in \gdr{4}. Applied to M31, M33, and IC~10, the same pipeline agrees with most independent proper motions at the $\approx$15\,\muasyr\ level. We fit the galaxy proper motions with a linear-theory template for the dipole expected from the Sun's motion relative to the Local Volume, and find an amplitude $A = 0.57 \pm 0.33$, where $A = 1$ is expected. A dipole fit with a free direction gives 261\,\kms\ toward $(l, b) = (100^\circ, -61^\circ)$, consistent within its large errors with the expected 311\,\kms\ toward $(106^\circ, -5^\circ)$. The 95\% upper limit on the secular-parallax amplitude, 110\,\muasyr\,Mpc, is 30 times below the \gdr{2} limit. The result passes our validation tests and is stable under variations of the analysis. At $1.7\sigma$, we present this as tentative evidence for secular parallax beyond the Local Group and a proof of concept of the technique. \gdr{5} should measure the same dipole at $\approx$4$\sigma$.
\end{abstract}


\section{Introduction} \label{sec:intro}

An observer moving with velocity $\vv$ relative to distant objects sees them drift across the sky in the direction
opposite to $\vv$, with an angular speed inversely proportional to their distance. This drift is the secular parallax \citep{kardashev1986}.
Secular parallax has two regimes. Within
$\sim$10\,Mpc, galaxies share most of the Local Group's motion, so it measures the Sun's velocity relative to the Local Volume (the galaxies within $\sim$12\,Mpc), which is dominated by the Sun's orbit in the Galaxy. That velocity is well known \citep{courteau1999, tully2008}, which makes the nearby regime a test of the technique.

Beyond $\sim$100\,Mpc it measures the Sun's velocity relative to the CMB frame, which is 370\,\kms\ \citep{planck2020}, or a drift of 78\,\muasyr\ at 1\,Mpc, falling as $1/D$. Measuring it would
determine our velocity relative to a distant rest frame from geometry alone, independent of redshifts and of the CMB. This is of particular interest because the number-count dipoles of radio galaxies and quasars are in potential tension with a purely
kinematic origin of the CMB dipole \citep{secrest2021, landstrykowski2025}. In the longer term, secular parallax could
be used to measure geometric distances and the Hubble constant \citep{ding2009, hall2019, croft2021}.

The extragalactic secular parallax is small, and measuring it requires precise astrometry of many galaxies.
\citet{paine2020} obtained an upper limit of $\approx$3500\,\muasyr\,Mpc on the secular-parallax amplitude (the drift at 1\,Mpc), 45 times the CMB value, from 232 galaxies with proper motions (PMs) from the second data release of
\textit{Gaia} \citep[\gdr{2};][]{prusti2016, gaiadr2}, limited by large-scale systematics of $\sim$40\,\muasyr, and
\citet{maloney2026} found no signal in $\approx$67,000 galaxies with \gdr{2} and \gdr{3} \citep{gaiadr2, vallenari2023} positions. Galaxy
nuclei are extended, which makes their \textit{Gaia} centroids less precise and more prone to systematics
\citep{paine2020}. In the CMB regime, beyond $\sim$100\,Mpc, the drift is below 1\,\muasyr\ and systematics dominate even more strongly. A search for this
distance-dependent pattern in \gdr{4}, using galaxies with known distances, does not detect it \citep{gaiacrf4}.

However, galaxies within a few Mpc, which carry most of the information on the extragalactic dipole
\citep{paine2020}, contain point sources that \textit{Gaia} resolves: supergiants, compact clusters, and \ion{H}{2} regions; here we refer to all of these as resolved stars. If these resolved stars can be separated from the Milky Way foreground, their proper motions trace the motion of their host galaxy. Such resolved-star PMs have been measured with \textit{Gaia} for galaxies within
1\,Mpc \citep{helmi2018, fritz2018, vandermarel2019, battaglia2022}. Within the Local Group, the measured PMs (including those of M31, M33, and IC~10 from the Hubble Space Telescope, HST, and the Very Long Baseline Array, VLBA;
\citealt{brunthaler2005, brunthaler2007, sohn2012}) are dominated by the reflex of the Sun's motion, so secular parallax is
already seen there. It has not been detected beyond the Local Group. The 5.5-yr baseline of \gdr{4} brings galaxies at several Mpc within reach with this method. Their dipole measures the Sun's velocity relative to the Local Volume, which is expected to be close to its velocity
relative to the Local Group, $\approx$318\,\kms\ toward $(l, b) \approx (106^\circ, -6^\circ)$ \citep{tully2008}, a direction 134$^\circ$ from the CMB apex (the direction of the Sun's motion relative to the CMB).

In this paper, we measure this Local Volume secular parallax with the resolved stars of 80 galaxies at 1.96--11.1\,Mpc in \gdr{4}, and present the first tentative evidence for secular parallax beyond the Local Group and a proof of concept of the technique. We describe the data in
\S~\ref{sec:data}, the membership model, the secular-parallax model, and the error model in \S~\ref{sec:method}, the
comparison of our pipeline with independent PMs of three Local Group galaxies in \S~\ref{sec:validation}, the results with
the validation and robustness tests in \S~\ref{sec:results}, and our conclusions in \S~\ref{sec:conclusions}.
Appendix~\ref{app:galaxies} lists these 80 galaxies.

\begin{figure*}[t]
\centering
\includegraphics[width=\textwidth]{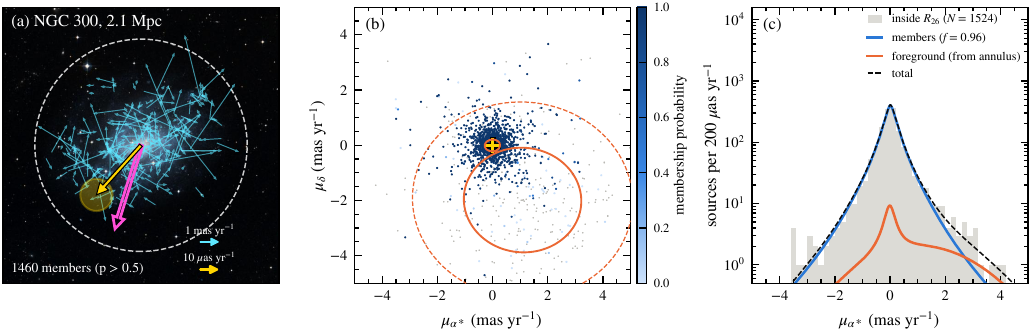}
\caption{Resolved member stars of an example galaxy, NGC~300 in \gdr{4}.
(a) Image from the second Digitized Sky Survey (DSS2) with the PMs of member stars (cyan; membership probability $p_{\rm mem} > 0.5$), the galaxy PM from the mixture
model (yellow, with its $1\sigma$ statistical error shown by the circle), and the expected secular parallax (magenta). 
The dashed circle is the optical radius $\Rtt$.
(b) PMs of sources inside $\Rtt$, colored by $p_{\rm mem}$, and of the foreground annulus estimated from 2--3\,$\Rtt$. The orange
contours enclose 68\% (solid) and 95\% (dashed) of the extreme-deconvolution foreground model, which is the intrinsic PM distribution of the foreground before convolution with the measurement errors, so foreground sources can fall outside them; the yellow cross is the galaxy PM. The panel spans the selection window, $|\vmu| < 5$\,\masyr.
(c) The PM distribution inside $\Rtt$ along the $\mu_{\alpha*}$ direction and its mixture-model decomposition into members and foreground.
\label{fig:method}}
\end{figure*}

\section{Data} \label{sec:data}

Our measurement needs three ingredients: a catalog of nearby galaxies with distances (Section~\ref{sec:targets}), the \gdr{4} PMs of the
stars in them (Section~\ref{sec:sources}), and quasars to define a nonrotating reference frame (Section~\ref{sec:frame}).
The galaxy PMs and member-star catalog that we derive are publicly available (Appendix~\ref{app:galaxies}).

\subsection{Candidate galaxies} \label{sec:gaiadata} \label{sec:targets}

Our candidate local galaxies are the 1,183 galaxies at $1.5 < D < 12$\,Mpc and $|b| > 10^\circ$ in the union of the Updated Nearby Galaxy
Catalog \citep[UNGC;][]{karachentsev2013}, the Local Volume catalog of \citet{karachentsev2018}, Cosmicflows-4
\newtext{\citep{tully2023},} and the Local Volume Database \newtext{\citep[LVDB;][]{pace2024}, after we} merge the catalogs by position and remove
34 duplicate entries of the same galaxy under different names. \newtext{Where a galaxy appears in several catalogs, we adopt the distance} from \newtext{the first of the Local Volume catalog, the UNGC,
Cosmicflows-4, and the LVDB that lists it.}
The UNGC, which records the method behind each of its distances, lists tip of the red giant branch (TRGB) distances for 44 of the
80 galaxies of our final sample (Section~\ref{sec:gate}), and Cepheid (11), Tully--Fisher (8), or brightest-star (6) distances for 25 others. The remaining
11 rely on other methods or are not in the UNGC. We adopt the Local Volume catalog value for 78 of the 80 galaxies; this
catalog does not list its methods, and many of its distances are more recent than the UNGC values. They agree with the UNGC
distance within 5\% for 58 of the 78 galaxies in both catalogs, and with the Cosmicflows-4 TRGB distance within 5\% for 33 of
the 41 galaxies that have one. The optical radius \newtext{$\Rtt$, the radius of the Holmberg isophote ($B \approx 26.5$\,mag\,arcsec$^{-2}$),} is half the diameter
$a_{26}$ from the UNGC or, where it is missing,
is derived from the HyperLEDA $D_{25}$ \citep{paturel2003}, from the LVDB half-light \newtext{radius}, or from a size--stellar-mass relation. 

\subsection{Resolved stars in \gdr{4}} \label{sec:sources}

From \gdr{4} \citep{gaiadr4, gaiadr4astrom} we take every source within $\max(3\Rtt, 6')$ of each candidate and keep sources with five- or
six-parameter astrometric solutions and $G < 21$, with their catalog PMs, PM errors and correlations, and their $G$ and
$G_{\rm BP} - G_{\rm RP}$ photometry. We require that the parallax be consistent with zero
($|\varpi/\sigma_\varpi| < 3$) and $|\vmu| < 5$\,\masyr.
Sources inside $\Rtt$ are candidate member stars to the galaxy, and sources in the annulus $2\Rtt < r < 3\Rtt$ are used to model the Milky Way foreground. 
We adopt $\Rtt$ as the aperture because it approximates the edge of the optical disk, and so encloses most of the luminous young stars that \textit{Gaia} detects at these distances while limiting the foreground area. Foreground stars that remain inside $\Rtt$ are accounted for by the mixture model (Section~\ref{sec:galpm}). 
Of the 1,183 candidates, 423 have at least two selected sources inside $\Rtt$, and we fit the mixture model to these.

\subsection{Quasars and the reference frame} \label{sec:frame}

The \gdr{4} PMs contain two distance-independent patterns that are not secular parallax: a dipole caused by the acceleration of the Solar
System toward the Galactic center \citep{Titov2013, Truebenbach2017}, expected to be $\approx$5\,\muasyr\ \citep{klioner2021, klioner2022}, and
any residual rotation of the reference frame. Quasars are too distant to show measurable secular parallax, so their PMs trace only these
patterns. We fit the PMs of 1.27 million quasars at $|b| \geq 30^\circ$ from
the fourth \textit{Gaia} celestial reference frame (Gaia-CRF4; \citealt{gaiacrf4}) with a field of rotation, glide, and
vector spherical harmonics to $\ell = 5$ \citep{mignard2012}, and subtract it from every galaxy PM.  
The fitted glide, $6.0 \pm 0.5$\,\muasyr\ toward
$(l, b) = (6^\circ, -8^\circ)$, agrees with the expected galactic acceleration. At our galaxies' positions, the subtracted field has a
mean amplitude of 5.4\,\muasyr, about half of the median expected signal of our final sample (9.5\,\muasyr). 
As a robustness test, we also use the mean PM of the quasars around each galaxy as a local frame, which gives a consistent result (Section~\ref{sec:robustness}).

\section{Method} \label{sec:method}

We measure the PM of each galaxy from its member stars (Section~\ref{sec:galpm}), account for internal rotation (Section~\ref{sec:rotation}),
and remove failed fits (Section~\ref{sec:gate}). We then fit the PMs of the remaining galaxies with a model of the secular parallax
(Section~\ref{sec:sigmodel}), using a covariance that includes systematic errors and peculiar velocities (Section~\ref{sec:fit}).

\subsection{Galaxy proper motions from member stars} \label{sec:galpm} \label{sec:mixture}

A key step of our analysis is to separate stars that belong to nearby galaxies from stars in our Milky Way. To do that, we fit a membership model to each of the 423 galaxies with at least two sources. 

We model the PMs $\vmu_j$ of the $N_{\rm in}$ sources inside $\Rtt$ of each galaxy
as a mixture of the galaxy's member stars and foreground interlopers:
\begin{equation}
\begin{split}
  p(\vmu_j) = {}& f\, \mathcal{N}\!\left(\vmu_j \,|\, \vmu_{\rm g},\, s^2 \mathsf{C}_j\right) c_{\rm m}(c_j) \\
  &+ (1 - f)\, F(\vmu_j \,|\, \mathsf{C}_j)\, c_{\rm f}(c_j),
\end{split}
\label{eq:mixture}
\end{equation}
where $\vmu_{\rm g}$ is the galaxy PM, $s$ an error-inflation factor for the members, $f$ the member fraction, $c_j$ the
color $G_{\rm BP} - G_{\rm RP}$ (Figure~\ref{fig:method}), and $\mathsf{C}_j$ the error covariance of source $j$.

The foreground PM distribution is learned from the annulus. We fit the annulus PMs by extreme deconvolution \citep{bovy2011} with
$K = 2$ Gaussian components for galaxies with more than 40 annulus sources, and $K = 1$ otherwise.
In 10 of the 80 galaxies, all at high latitude (including NGC~55 and NGC~300), one of the two components is narrow and
centered at zero PM (Figure~\ref{fig:method}b,c). It represents background quasars and compact galaxies, which have no
measurable PM and lie behind the galaxy as well as in the annulus: 68\% of the annulus sources consistent with zero PM are
\gdr{4} quasar or galaxy candidates, and without the CRF4 and DSC-classified ones the narrow component disappears.
Refitting NGC~55 and NGC~300, which carry 26\% of the weight of the dipole fit, without this component, with one or three
components, with the annulus at 2.5--3\,$\Rtt$, or without these background sources changes $A$ by at most 0.015.

The color factors $c_{\rm m}$ and $c_{\rm f}$ are the $G_{\rm BP} - G_{\rm RP}$ distributions of the members, estimated from the
inner sources minus the area-scaled annulus, and of the annulus sources. Sources without a color get unit density in both
components.

The number of annulus sources, $N_{\rm ann}$, is
Poisson-distributed with mean $\lambda = a N_{\rm in} (1 - f)$, where $a$ is the ratio of the annulus and inner areas. The full likelihood function is then
\begin{equation}
  \ln\mathcal{L} = \sum_{j=1}^{N_{\rm in}} \ln p(\vmu_j) + N_{\rm ann}\ln\lambda - \lambda
  - \frac{(\ln s - \ln 1.3)^2}{2 \times 0.7^2},
  \label{eq:like}
\end{equation}
where the last term is a weak log-normal prior on $s$. The membership probability $p_{\rm mem}$ of a source is the posterior weight of the
member component, and the number of members is $N_{\rm mem} = f N_{\rm in}$.

\begin{figure*}[t]
\centering
\includegraphics[width=\textwidth]{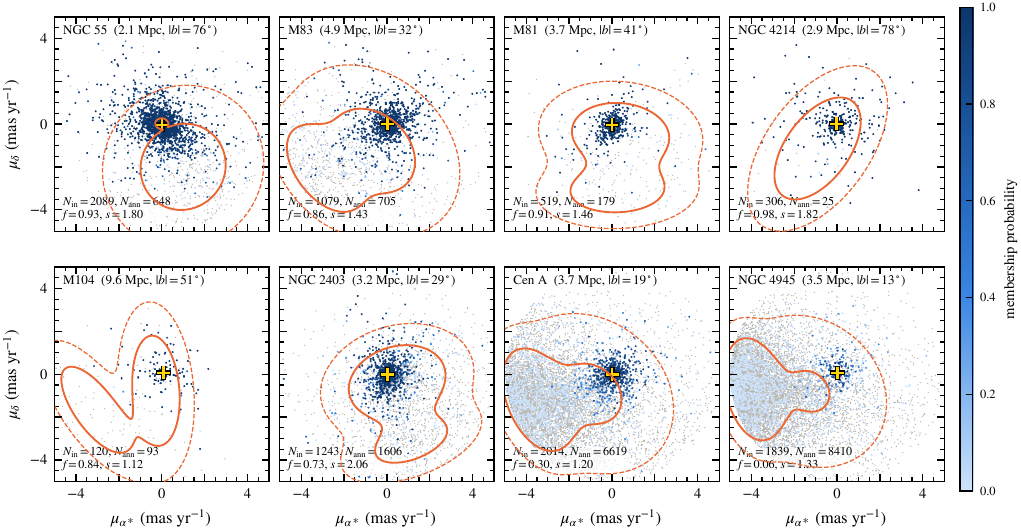}
\caption{The membership mixture for eight galaxies of the dipole sample, from nearly foreground-free fields to fields
where the foreground dominates. Symbols and contours as in Figure~\ref{fig:method}(b); every selected source is shown. Cen~A ($f = 0.30$) and NGC~4945
($f = 0.06$) enter the dipole sample through the rich-galaxy exemption of the quality cut (\S\ref{sec:gate}).
\label{fig:gallery}}
\end{figure*}

Figure~\ref{fig:gallery} shows the PM plane of eight more galaxies that
span the range from nearly foreground-free fields ($f \approx 0.95$) to low-latitude fields where members are as few as 6\% of the inner sources. In all cases the members form a compact clump, broadened by their errors, on top of the broad foreground distribution.

\subsection{Internal rotation} \label{sec:rotation}

Disk rotation moves the members on opposite sides of a galaxy in opposite directions. If the members sample the disk symmetrically, rotation does not shift the mean PM. However, if the members are distributed asymmetrically, rotation can bias the mean PM. We treat this effect in two ways depending on the number of members.

For the 16 galaxies with $N_{\rm mem} \geq 200$ we fit the center-of-mass (COM) PM jointly with a flat rotation curve,
\begin{equation}
  \vmu_j = \vmu_{\rm COM} + \frac{\kappa V_{\rm rot}}{D}\, \hat{\mathbf{t}}_j,
\end{equation}
by weighted least squares with weights $p_{{\rm mem},j} / (s^2 \sigma_j^2)$, where $V_{\rm rot}$ is the rotation speed, $\sigma_j$ is the PM error of source $j$ in each component, $\kappa$ converts a velocity over a distance to a PM
(Equation~\ref{eq:secpar}), and $\hat{\mathbf{t}}_j$ is the sky-projected unit tangential direction at the source's position in a thin disk. The COM covariance is marginalized over $V_{\rm rot}$ and inflated by the reduced $\chi^2$ if it is greater than 1. 

For galaxies with fewer member stars, we compute the membership-weighted mean PM that rotation would induce, $\vmu_{\rm rot}$, from the
same disk geometry with the UNGC rotation amplitude, and
add $\sigma_{\rm rot}^2 = |\vmu_{\rm rot}|^2$ to the error budget.
The median $\sigma_{\rm rot}$ is 0.6\,\muasyr, negligible compared with the other terms (Section~\ref{sec:fit}).

\subsection{The quality cut} \label{sec:gate}

Fits to galaxies whose inner region is dominated by foreground can lock onto a clump of Milky Way halo stars: they return
low member fractions, galaxy PMs of several \masyr, and small formal errors, and without a cut they dominate the dipole
fit. We therefore apply a quality cut, with these requirements:
\begin{itemize}
  \item A converged fit with finite, positive variances.
  \item At least 10 members and $f \geq 0.4$. Galaxies with at least 100 members are exempt from the limit on $f$ (the rich-galaxy
  exemption), because their members stand out even against a dense foreground (Figure~\ref{fig:gallery}).
  \item $|\vmu_{\rm g}| < 500$\,\muasyr, more than ten times any expected signal.
  \item $s < 3$, which rejects fits whose member component has broadened to absorb foreground stars.
  \item At least 10 annulus sources, so that the foreground model is defined.
\end{itemize}
We chose these thresholds to remove the failed fits, which also give a $\chi^2$ per degree of freedom of $\approx$190 when
included, not by the amplitude of the dipole. We vary each threshold in robustness tests and get $A = 0.54$--0.64 (Section~\ref{sec:robustness}). Of the 423 fitted galaxies, 80 pass the cut, in 60 groups; we call these the dipole sample. They have 13,041
member stars in total and a median of 48 members per galaxy. 
The median galaxy PM uncertainty of our 80 galaxies is 68\,\muasyr, and the median expected signal is
9.5\,\muasyr. With the full error budget of Section~\ref{sec:fit}, the highest signal-to-noise ratios, of NGC~300 and NGC~55, are 1.3.

\subsection{Secular-parallax model} \label{sec:sigmodel}

If the Sun moves with velocity $\vv_\odot$ and galaxy $i$, at distance $D_i$, moves with velocity $\mathbf{u}_i$, the
galaxy's PM is
\begin{equation}
  \vmu_i = -\frac{\kappa}{D_i}\, \mathsf{P}_i \left(\vv_\odot - \mathbf{u}_i\right),
  \label{eq:secpar}
\end{equation}
where $\kappa = 0.2109$\,\muasyr\ per \kms\,Mpc$^{-1}$ and $\mathsf{P}_i$ projects a velocity vector onto the tangent plane in the
$(\mu_{\alpha*}, \mu_\delta)$ basis. Both velocities are in the same frame, and the minus sign expresses that galaxies drift
away from the apex of the Sun's motion relative to them. Whatever its size and direction, a velocity of the Sun relative to
the galaxies therefore produces a curl-free dipole of PMs with an amplitude $\kappa v \sin\theta / D$ at angle $\theta$
from the apex.


To predict the signal we need the velocity $\mathbf{u}_i$ of each galaxy. We do not know these individually, but nearby galaxies are pulled
by the same large-scale structure as the Local Group and so share most of its motion relative to the CMB, by an amount that falls with
distance. Linear theory gives the expected shared motion: a galaxy at distance $D$ shares a fraction $R_\perp(D)$ of the CMB-frame velocity $\mathbf{u}_{\rm LG}$ of
the Local Group in its transverse components, where $R_\perp(D) = \psi_\perp(D)/\psi_\perp(0)$ is the normalized transverse velocity correlation function,
\begin{equation}
  \psi_\perp(r) = \frac{(f_{\rm g} H_0)^2}{2\pi^2} \int dk\, P(k)\, S^2(kR_s)\, \frac{j_1(kr)}{kr},
  \label{eq:psiperp}
\end{equation}
with the linear matter power spectrum $P(k)$, the growth rate $f_{\rm g} = \Omega_m^{0.55}$, the spherical Bessel function $j_1$, and a
Gaussian smoothing $S(kR_s) = e^{-k^2R_s^2/2}$ with $R_s = 3$\,Mpc. We compute $P(k)$ from the no-wiggle transfer function of
\citet{eisenstein1998} with $h = 0.674$, $\Omega_m = 0.315$, $\Omega_b = 0.049$, $n_s = 0.965$, and $\sigma_8 = 0.811$
\citep{planck2020params}. The smoothing separates the coherent bulk flow, which
linear theory describes, from nonlinear motions on group scales and below, which we treat as noise through the
peculiar-velocity terms of Section~\ref{sec:fit}. We choose 3\,Mpc, of order the size of galaxy groups. Because $R_\perp$
depends only weakly on $R_s$, smoothing scales of 2 and 5\,Mpc change the template amplitude $A$ defined below by less than 1\% (Section~\ref{sec:robustness}).
The expected velocity of the Sun relative to the galaxy at $D$ is therefore
\begin{equation}
  \vv_{\rm eff}(D) = \vv_{\odot,\rm CMB} - R_\perp(D) \left(\vv_{\odot,\rm CMB} - \vv_{\odot,\rm LG}\right),
  \label{eq:veff}
\end{equation}
with $\vv_{\odot,\rm CMB} = 370$\,\kms\ toward $(264^\circ, 48^\circ)$ \citep{planck2020}. The difference
$|\vv_{\odot,\rm CMB} - \vv_{\odot,\rm LG}| = 633$\,\kms\ is the CMB-frame velocity of the Local Group. In the nearby limit,
galaxies share all of the Local Group's motion, and we see only the Sun's motion relative to the Local Group; in the distant limit, they
share none of it, and we see the Sun's full motion relative to the CMB. Because
$R_\perp \geq 0.90$ over 2--11\,Mpc, $\vv_{\rm eff}$ is close to the Sun's velocity relative to the Local Group: it lies
within $6^\circ$ of the Sun$\rightarrow$Local Group apex, and its size falls from 316 to 261\,\kms\ over the distances of our sample.
$\vv_{\rm eff}$ approaches $\vv_{\odot,\rm CMB}$ only beyond $\sim$100\,Mpc, so our measurement
does not constrain the Sun's velocity relative to the CMB. Numerical-action reconstructions of the orbits of nearby
galaxies \citep{shaya2017} predict the motions of individual galaxies and could replace the linear template in future
analyses.

We fit two models. In the \emph{local-flow template model}, the Sun's velocity relative to galaxy $i$ is
$\vv_{\odot,i} = A\,\vv_{\rm eff}(D_i)$, with $A = 1$ expected. This model tests whether the observed pattern has the
predicted amplitude, given the predicted direction and distance dependence.
The \emph{free dipole model} fits one three-dimensional velocity $\vv$ (a speed and an apex $(l, b)$) common to all
galaxies, which measures the speed and apex of the Sun's
motion relative to the sample without assuming its direction.

We compare each fit with its expected value for our sample, obtained by applying the same fit to the noise-free template prediction
with $A = 1$, which accounts for the sky and distance distribution of the galaxies. For the free dipole this is 311\,\kms\ toward
$(l, b) = (106^\circ, -5^\circ)$. We refer to this as the expected velocity for our sample, and to its direction as the expected apex.

In both models, the fiducial analysis removes distance-independent PMs (including the Solar System's acceleration and residual
frame rotation) by subtracting the quasar field (Section~\ref{sec:frame}).

\subsection{Covariance and model fitting} \label{sec:fit} \label{app:errors}

\begin{figure*}[t]
\centering
\includegraphics[width=\textwidth]{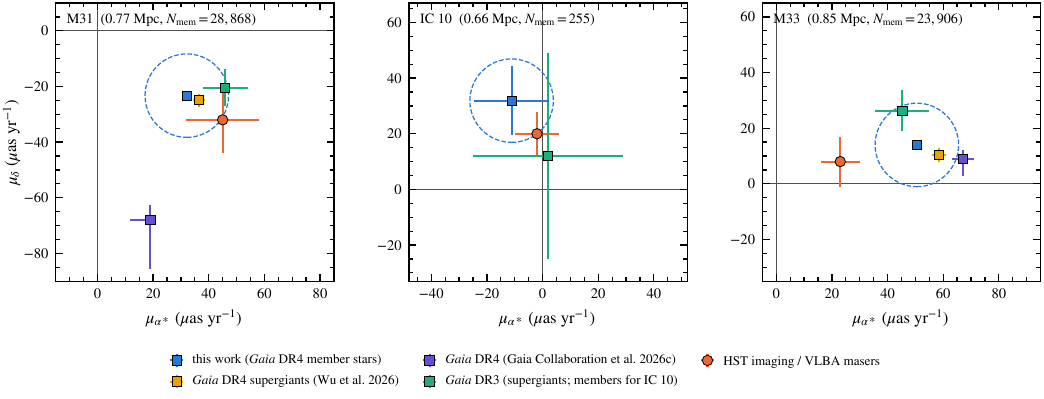}
\caption{Validation on Local Group galaxies. Our \gdr{4} PMs of M31, IC~10, and M33 from the pipeline used for the dipole sample (blue squares), compared with HST imaging (M31) and VLBA water-maser (IC~10, M33) PMs (orange circles),
\gdr{3} PMs of supergiants (M31, M33; \citealt{wu2025}) and member stars (IC~10; \citealt{bennet2024}) (green squares), and two other \gdr{4} analyses: supergiants (yellow; \citealt{wu2026}) and the systemic PMs of \citet[purple]{gaiadr4mc}.
Our statistical errors for M31 and M33 are smaller than the symbols. The dashed circles represent the 15\,\muasyr\ radius of the systematic floor of the dipole fit.
Our PMs agree with the HST and VLBA PMs of M31 and IC~10 and with the other supergiant PMs. However, they differ from the VLBA
PM of M33, as all \textit{Gaia}-based values do, and from the systemic PM of M31 from \citet{gaiadr4mc}.
\label{fig:calib}}
\end{figure*}

We fit both models by generalized least squares (GLS), which weights the PMs by the inverse of their full covariance. For the free
dipole we assume a flat prior on $\vv$, so that its posterior is Gaussian, and derive the speed and apex by Monte Carlo draws.

The covariance of the frame-corrected galaxy PMs determines both the weights of the dipole fits and their errors. For galaxies $i$ and $j$,
\begin{equation}
\begin{split}
  \mathsf{C}_{ij} = {}&\delta_{ij}\Big[ \eta^2 \mathsf{C}^{\rm stat}_i + \Big(\sigma_{\rm fl}^2 + \sigma_{{\rm rot},i}^2 \\
  &\qquad + \frac{\kappa^2\sigma_{\rm int}^2}{D_i^2} + f_D^2 |\vmu_{{\rm exp},i}|^2 \Big)\mathsf{I} \Big] \\
  &+ \delta_{g(i)g(j)}\, \frac{\kappa^2\sigma_g^2}{D_i D_j}\, \mathsf{P}_i \mathsf{P}_j^{\rm T} ,
\end{split}
\label{eq:cov}
\end{equation}
whose terms describe five sources of statistical and systematic uncertainty:
\begin{itemize}
\item \emph{Measurement errors.} $\mathsf{C}^{\rm stat}_i$ is the covariance of the galaxy PM from the mixture fit, which already includes the error inflation $s$ of the member stars. The fitted $s$ has a median of 1.5 and no clear trend with member density or magnitude, so the \gdr{4} PM errors of these faint resolved stars in crowded fields are underestimated by about 50\%. A global factor $\eta$ allows for any remaining misestimate; restricted maximum likelihood \citep[REML;][]{patterson1971} on the template model gives $\eta = 1.10$ as the fiducial.
\item \emph{Systematic floor.} $\sigma_{\rm fl} = 15$\,\muasyr\ per galaxy and component allows for PM errors that are common to the resolved stars of one field and do not average down with the number of members, such as the spatially correlated systematics of \textit{Gaia} astrometry on sub-degree scales \citep{lindegren2021}. The dipole sample itself does not require a floor: fitted jointly with $\eta$ by REML, it prefers 0--8\,\muasyr. We adopt 15\,\muasyr\ as a conservative choice. The comparison with the HST and VLBA PMs of M31, IC~10, and M33 gives $\chi^2$ equal to the number of components for a floor of 11\,\muasyr\ and is also consistent with 15\,\muasyr\ (Section~\ref{sec:validation}). Floors of 10, 20 and 30\,\muasyr\ give $A = 0.57$, 0.58 and 0.60 (Section~\ref{sec:robustness}).
\item \emph{Internal rotation.} $\sigma_{{\rm rot},i}$ is the PM shift that rotation could produce where it is not fitted
  (\S\ref{sec:rotation}).
\item \emph{Peculiar velocities.} Each galaxy moves relative to the template with a random transverse velocity of dispersion $\sigma_{\rm int} = 100$\,\kms\ within its group, of order the velocity dispersions of nearby groups, and each group moves as a whole with a dispersion $\sigma_g = 150$\,\kms, generous compared
with the cold local flow, whose velocity dispersion is only $\approx$25\,\kms\ \citep{karachentsev2009}. The group term is common to all galaxies with the same group label $g$ and therefore correlates their PMs.
\item \emph{Distance errors.} A fractional distance error $f_D = 7\%$, typical of TRGB distances, changes the expected PM $\vmu_{{\rm exp},i}$ by $f_D|\vmu_{{\rm exp},i}|$ with $A=1$. Some galaxies have less precise distances; assigning 15--30\% errors to those with group-membership, Tully--Fisher, brightest-star or Hubble-flow distances in the UNGC leaves $A$ unchanged ($0.574 \pm 0.328$), as does a 15\% error for all galaxies (Section~\ref{sec:robustness}).
\end{itemize}
Of these terms, the measurement errors dominate for all but the galaxies with the most members. In the robustness test, we vary these uncertainty terms to test their impact on our results (Section~\ref{sec:robustness}).

The group term requires knowing which galaxies move together. We assign each galaxy with a positive tidal index $\Theta_1$, which compares the strongest tidal force from a
neighbor with the cosmic expansion \citep{karachentsev2013}, to the group of its UNGC main disturber, and LVDB dwarfs to
their listed host. These labels alone would split physical groups, because main-disturber relations are not transitive
(e.g., M81 is assigned to `M82' and M82 to `M81'). We therefore merge all galaxies linked
directly or through a chain of main disturbers into one group, which gives 60 groups for the 80 galaxies of the dipole
sample. One chain closes before reaching its host: NGC~3077 names the Garland, a small neighbor outside our candidate list, so we assign it
to its own group rather than joining M81; assigning it to the M81 group changes $A$ by 0.002.

We also estimate the error on $A$ in a way that does not assume this covariance. We multiply the residuals about the template fit by a
random sign for each group, which keeps their scatter and their correlations within a group, refit, and take the scatter of $A$ over many
such mocks. This sign-flip error (0.27) is smaller than the GLS error (0.33), so we adopt the GLS error as the fiducial and quote the
sign-flip error alongside it.

\section{Comparison with independent proper motions} \label{sec:validation} \label{sec:ext} \label{app:validation}

\begin{figure*}[t]
\centering
\includegraphics[width=\textwidth]{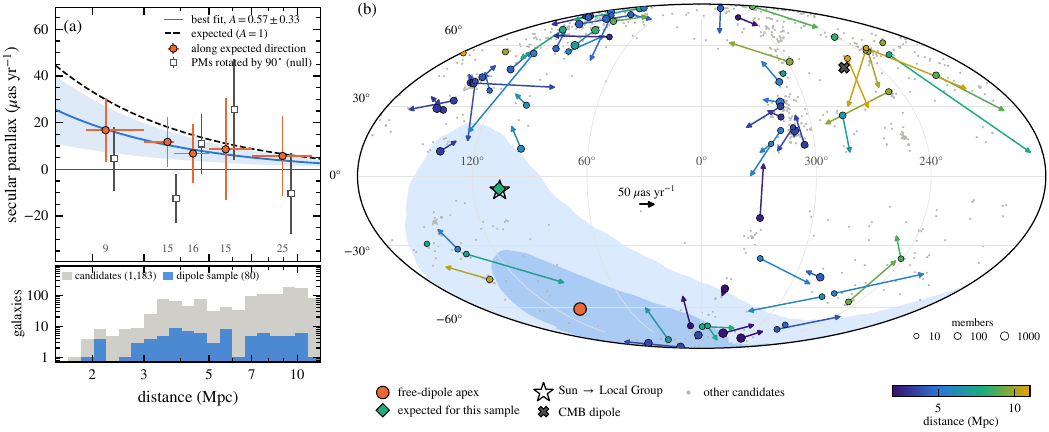}
\caption{The secular parallax of the Local Volume. (a) Secular parallax against distance, in five distance bins with edges at 1.9, 3.0, 3.8, 5.0, 7.0, and 11.2\,Mpc: the component
along the expected direction (orange) and the same fit to the PMs rotated by 90$^\circ$ (gray squares), which is the rotated-PM validation test of Table~\ref{tab:nulltests} in each bin. Each point is the template amplitude
fitted in that bin times the PM predicted for a galaxy $90^\circ$ from the apex. The dashed curve is the
expectation ($A = 1$) and the blue curve and band the fit to all 80 galaxies. The two nearest bins carry about 80\% of the weight, so the panel is consistent
with the $1/D$ fall but does not test it. Below: the distance distributions of the 1,183 candidates and the 80 galaxies of the dipole sample.
(b) The galaxies in Galactic coordinates: the dipole sample with its PMs after the quasar-frame correction, colored by
distance, with symbol size growing with the number of member stars, and the other candidates in gray. The shaded regions are the
68\% and 95\% credible regions of the free-dipole apex; markers show its best fit, the apex expected for this sample (diamond), the Sun's motion relative to the Local Group
(open star; the two nearly coincide), and the CMB dipole. We note that single-galaxy PMs are mostly noise, so the dipole is not visible by eye in these arrows.
\label{fig:result}}
\end{figure*}

Local Group galaxies are the only ones with independent PMs precise enough to test our pipeline, so we run the same
pipeline, with the same selection, mixture model, color term, COM + rotation fit, and quasar-field correction, on M31,
IC~10, and M33. Figure~\ref{fig:calib} compares our PMs with HST imaging PMs of M31 \citep{sohn2012},
corrected for internal kinematics \citep{vandermarel2012} and combined by \citet{vandermarel2019}; VLBA PMs of water masers
in M33 \citep{brunthaler2005} and IC~10 \citep{brunthaler2007}; \gdr{3} PMs of the supergiants of M31 and M33
\citep{wu2025} and of HST-selected members of IC~10 \citep{bennet2024}; and two other analyses of the same \gdr{4} data,
the supergiant PMs of \citet{wu2026} and the systemic PMs of \citet{gaiadr4mc}. With 24,000--29,000 members, M31 and M33 have a
statistical precision of 1.5\,\muasyr, so the comparison is dominated by the systematic floor of 15\,\muasyr\ per galaxy
(Section~\ref{sec:fit}; dashed circles). We quote all differences below with this floor included and the two PM components combined.

Our M31 PM, $(32, -23)$\,\muasyr, agrees with HST
and with the \gdr{3} and \gdr{4} supergiants within $0.4\sigma$, but like them differs from the full-sample \gdr{4} systemic PM
of \citet{gaiadr4mc}, by 47\,\muasyr\ ($2.5\sigma$).
\citet{wu2026} trace this offset to Milky Way foreground stars, whose PMs toward M31 are predominantly negative in $\mu_\delta$. 

Our M33 PM, $(51, 14)$\,\muasyr, agrees with the other \textit{Gaia} values within $0.6\sigma$ but differs from the VLBA value by 28\,\muasyr\
($1.2\sigma$), as all \textit{Gaia}-based values do: all \gdr{3} and \gdr{4} values lie 22--44\,\muasyr\ from the maser value in
$\mu_{\alpha*}$. The tension is therefore between \textit{Gaia} and the VLBA rather than specific
to our pipeline.  Our IC~10 PM agrees with the VLBA and \gdr{3} within $0.3\sigma$.


Our pipeline also detects the rotation of M31 and M33 ($186 \pm 6$ and $96 \pm 8$\,\kms), below their
\ion{H}{1} rotation speeds of 230--264\,\kms\ \citep{chemin2009} and 125\,\kms\ \citep{kam2017}. The stellar rotation fitted with
a flat curve is expected to lag the gas, because of the rising inner rotation curve and asymmetric drift
\citep{gaiadr4mc}. 

The six PM components of the HST and VLBA comparisons, which are independent of \textit{Gaia}, give $\chi^2 = 17.7$
without a systematic floor and $\chi^2 = 4.0$ with our 15\,\muasyr\ floor, which motivates our floor.
The other comparisons reuse our three PMs and partly the same \textit{Gaia} data, so they are not independent. The Local Group comparison
has two limits: it does not test the pipeline at the level of the expected signal (median 9.5\,\muasyr), and M31 and M33 have more than
20,000 members each, whereas the median galaxy of our dipole sample has 48. 

One galaxy of the dipole sample, M81 at 3.7\,Mpc, also has an independent PM. \citet{Truebenbach2017} measured the PM of
its radio nucleus with VLBA astrometry at 8.3\,GHz, phase-referenced to a background quasar, as $(-5.4 \pm 2.3, -19.2 \pm 2.0)$\,\muasyr;
at this frequency the nucleus is stable in the frame of the galaxy to $\lesssim$10\,\muasyr\ \citep{martividal2011}. Our PM from 474
member stars, $(0 \pm 12, -35 \pm 14)$\,\muasyr, agrees with it ($\chi^2 = 1.4$ for 2 degrees of freedom without the floor).
This tests the pipeline on a galaxy at the distances of our sample, although only at the level of our errors of
$\approx$13\,\muasyr. The VLBA PM itself agrees with the secular parallax expected for M81, $(+3, -15)$\,\muasyr, within the
scatter expected from peculiar velocities.


\section{Results} \label{sec:results}

\begin{figure}[t]
\centering
\includegraphics[width=\columnwidth]{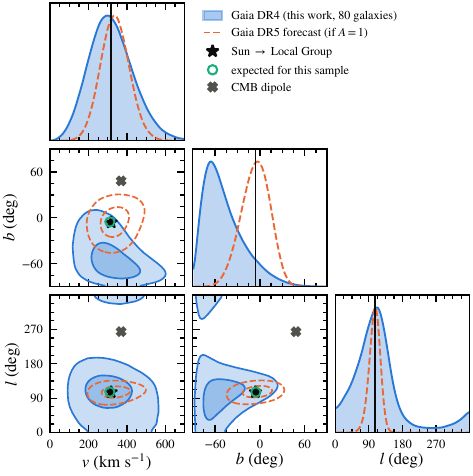}
\caption{Posterior of the free dipole in speed and apex $(l, b)$ (contours: $1\sigma$ and $2\sigma$ in two dimensions).
Blue: this work. Orange dashed: \gdr{5} forecast for the same galaxies, centered on the expected dipole, with the star PM errors scaled as $T^{-1.5}$, where $T = 10.5$\,yr is the \gdr{5} baseline. The star and vertical lines mark the Sun's motion relative
to the Local Group, the open circle the expectation for this sample, and the cross the CMB dipole.
\label{fig:corner}}
\end{figure}

We first compare the measured dipole with the expected one (Section~\ref{sec:fits}), then test whether systematics could produce or bias it
(Section~\ref{sec:null}), and check how much it depends on our analysis choices (Section~\ref{sec:robustness}). We close with a forecast for
\gdr{5} (Section~\ref{sec:dr5}).

\subsection{Template and free-dipole fits} \label{sec:fits}

Our local-flow template model and free dipole model answer two different questions: does the measured amplitude agree with the prediction of the local-flow template, and
does the dipole point in a consistent direction if we do not assume its direction? 

Our local-flow template fit to the 80 galaxies gives
\begin{equation}
    A = 0.57 \pm 0.33 \quad (\pm 0.27~\text{sign-flip error}).
\end{equation}
This is $1.7\sigma$ from zero ($2.1\sigma$ with the sign-flip error) and $1.3\sigma$ below the expected $A = 1$. The best-fit
$\chi^2 = 155.1$ for 159 degrees of freedom ($p = 0.57$) shows that the covariance describes the scatter of the galaxy PMs well.
The galaxies at $D < 5$\,Mpc carry nearly all the dipole signal, and each distance bin agrees with the overall value (Figure~\ref{fig:result}a).

If we do not assume the direction, the data constrain the dipole only weakly. The best fit is $|\vv| = 261$\,\kms\ toward
$(l, b) = (100^\circ, -61^\circ)$, which is consistent with the expected velocity. However, the free fit alone does not significantly
exclude zero: $\vv = 0$ lies outside the 83\% credible region of the posterior ($p = 0.17$), or the 92\% region with the sign-flip errors.
With errors of 125\,\kms\ per component, noise alone gives a
dipole with a median length of 185\,\kms, so the length of the fitted dipole carries little information by itself.
Figure~\ref{fig:corner} shows the posterior: the velocity is
$312^{+121}_{-106}$\,\kms\ (median and 68\% interval; the median exceeds the best fit because noise lengthens a vector on average), and the apex lies at $l = 107^{+50}_{-50}$\,deg and $b = -53^{+33}_{-20}$\,deg, $56^\circ$ from
the expected apex, mostly in latitude. The expected velocity for this sample and the Sun's motion relative to the Local
Group lie inside the 70\% credible region.

These fits also set upper limits on the signal. At 95\% confidence, the template fit gives $A < 1.1$ (one-sided), and the free-dipole
posterior, for a flat prior on $\vv$, gives $|\vv| < 520$\,\kms, or a dipole amplitude $\kappa|\vv| < 110$\,\muasyr\,Mpc. The latter is
about 30 times lower than the 95\% upper limit of $\approx$3500\,\muasyr\,Mpc that \citet{paine2020} obtained for a free dipole with \gdr{2}.
\citet{maloney2026} measured the near-field amplitude along the CMB direction from the \gdr{2} and \gdr{3} positions of
$\approx$67,000 galaxies with an uncertainty of 102\,\muasyr\,Mpc; our uncertainty on the same component, 25\,\muasyr\,Mpc,
is four times smaller.
Our limits rely on the quasar-based reference frame: if a rotation and a glide are also fitted on the galaxies themselves, they weaken to
$A < 2.2$ and $|\vv| < 1400$\,\kms.

A Local Volume at rest in the CMB frame, for which $\vv$ would equal the Sun's CMB-frame velocity, is excluded much more
strongly than zero velocity, at $4.9\sigma$. The reason is that the CMB apex (cross in Figure~\ref{fig:corner}) is $164^\circ$ from our best-fit apex, so the CMB velocity is much farther from our fit than zero velocity is.
This exclusion assumes that the quasar frame is correct: if we also fit a rotation and a glide on the galaxies themselves, it falls to
$1.3\sigma$ ($p = 0.18$).

At $1.7\sigma$, this is tentative evidence for, rather than a detection of, secular parallax beyond the Local Group. It constrains the Sun's
motion relative to the Local Volume from transverse motions, independent of redshifts. Because this velocity is dominated by the Sun's orbit in the Galaxy, which is known to about 1\%, our measurement demonstrates the technique rather than improving on it.

\subsection{Validation tests} \label{sec:null} \label{app:nulls}

\begin{deluxetable}{lccc}
\tabletypesize{\footnotesize}
\tablewidth{0pt}
\tablecaption{The expected value, measured value, and the $p$-value of the null hypothesis for our validation tests of the template fit to the 80 galaxies. \label{tab:nulltests}}
\tablehead{\colhead{Test} & \colhead{Expected} & \colhead{Measured} & \colhead{$p$-value}}
\startdata
\multicolumn{4}{l}{\textit{Goodness of fit}} \\
\quad Template fit, $\chi^2$ & 159 $\pm$ 18 & 155.1 & 0.57 \\
\multicolumn{4}{l}{\textit{Curl patterns}} \\
\quad Template amplitude of PMs rotated by 90$^\circ$ & 0 & $+0.00 \pm 0.33$ & 0.99 \\
\quad Curl dipole (fitted with the free dipole), $\chi^2$ & 3 & 3.0 & 0.40 \\
\multicolumn{4}{l}{\textit{Independent halves, $\Delta A$}} \\
\quad North $-$ south & 0 & $+0.49 \pm 0.66$ & 0.46 \\
\quad $(D < 5.1$\,Mpc) $-$ $(D \geq 5.1$\,Mpc) & 0 & $-0.24 \pm 1.61$ & 0.88 \\
\quad $N_{\rm mem} \geq 100$ $-$ $< 100$ & 0 & $+0.03 \pm 0.85$ & 0.98 \\
\multicolumn{4}{l}{\textit{Leave one out}} \\
\quad Max $|\Delta A|/\sigma_{\Delta A}$, 80 galaxies & $\approx 2.6$ & 3.3 & 0.06 \\
\quad Max $|\Delta A|/\sigma_{\Delta A}$, 60 groups & $\approx 2.5$ & 2.2 & 0.85 \\
\multicolumn{4}{l}{\textit{Distance dependence}} \\
\quad Slope $dA/d\ln D$ & 0 & $+0.15 \pm 0.96$ & 0.87 \\
\multicolumn{4}{l}{\textit{Foreground contamination}} \\
\quad Foreground reflex ($\mu$as\,yr$^{-1}$) & 0 & $-5 \pm 18$ & 0.80
\enddata
\tablecomments{Expected: the expectation value under the null hypothesis, with its standard deviation for $\chi^2$ tests. $p$: probability under the null hypothesis of a value at least as extreme, from the $\chi^2$ upper tail, or two-sided for single parameters. Leave one out: the largest shift of $A$ when one galaxy (group) is removed, in units of its expected scatter; expected: the median of the largest of $N$ unit Gaussian deviates; $p$ corrected for the $N$ trials. Curl dipole: $\mathbf{w} \times \hat{\mathbf{n}}/D$, fitted jointly with the free dipole, $\chi^2(\mathbf{w} = 0)$.}
\end{deluxetable}

For a typical galaxy, the expected signal is smaller than the systematic floor, so we must check that the measured dipole
is not produced by systematics. Three effects are our main concerns: residual systematics in the \gdr{4} reference
frame, Milky Way stars misidentified as members, and a few galaxies or groups that dominate the fit. We test for each using
statistics that should vanish, or subsamples that should agree, if the signal is secular parallax, and we test the pipeline
itself with injected signals (Table~\ref{tab:nulltests}). All fits use the fiducial GLS covariance.

Here we describe the main categories of validation tests in Table~\ref{tab:nulltests}: 
\begin{itemize}
\item \textit{Curl patterns.} Secular parallax and peculiar velocities should produce a curl-free pattern on the sky. If we rotate
every PM by $90^\circ$, $(\mu_{\alpha*}, \mu_\delta) \rightarrow (-\mu_\delta, \mu_{\alpha*})$, we turn such a pattern into a curl
(B-mode) pattern, so the template amplitude of the rotated PMs must vanish; we find $+0.00 \pm 0.33$. We also fit a curl
dipole jointly with the free dipole.
The joint fit gives $|\mathbf{w}| = 240$\,\kms\ with $\chi^2 = 3.0$ for 3 degrees of freedom and changes $A$ by only 0.01, so curl patterns, whether instrumental or physical, do not bias the result.
This length is close to that of the free dipole (261\,\kms), but it is what noise alone produces: each component of
$\mathbf{w}$ has an error of 129\,\kms, and a dipole of pure noise has a median length of 190\,\kms\ and exceeds
240\,\kms\ in 31\% of cases.

\item \textit{Independent halves.} We split the sample by Galactic hemisphere, at the median distance of 5.1\,Mpc, and at 100 members, and compare the amplitudes of the two halves; they all agree within $0.8\sigma$. We note that these tests are only as sensitive as the
weaker half allows. The galaxies beyond 5.1\,Mpc carry 4\% of the weight and give $A = 0.81 \pm 1.57$, so the near$-$far
difference, $-0.24 \pm 1.61$, could reveal only a difference several times larger than the expected signal, not one of
its size.

\item \textit{Leave one out.} We refit after removing each galaxy, and each group, in turn. Removing galaxy $i$ should change $A$
by a random amount of variance $\sigma_{-i}^2 - \sigma^2$, where $\sigma_{-i}$ is the error of the fit without that galaxy. The largest of the 80 changes, for M82, is 3.3 times its expected scatter, where $\approx$2.6 is typical for the largest of 80 Gaussian
deviates ($p = 0.06$ after correcting for the number of trials). M82 carries little weight, so this shifts $A$ by only $-0.05$. Removing whole groups, the largest change, 2.2, is as expected for 60 groups ($p = 0.85$).

\item \textit{Distance dependence.} We do not expect $A$ to depend on the distance within our sample range. Fitting the template with an amplitude $A_0 + A_1\ln(D/5.1\,{\rm Mpc})$ gives $A_1 = +0.15 \pm 0.96$: the data are consistent with the $1/D$ scaling of the template, with no significant additional distance dependence.

\item \textit{Foreground contamination.} Milky Way stars counted as members would pull a galaxy's PM toward the mean PM of halo
stars in its direction, which is dominated by the reflex of the Sun's Galactic motion. We add to the template a term
proportional to $(1 - f_i)$ along the solar-reflex direction of each galaxy. The amplitude of this term, $-5 \pm 18$\,\muasyr\ for $f = 0$, is consistent with zero, and including the term in the fit changes $A$ to $0.62 \pm 0.37$.

\item \textit{Synthetic fields.} The solar-reflex direction lies only $19^\circ$ from the expected apex, so we also test
the full pipeline for Milky Way contamination on synthetic fields. For each galaxy, the foreground inside $\Rtt$ is a random
subset of its own annulus stars, with their PMs, errors, magnitudes, and colors, moved to random positions inside $\Rtt$, and
the members are drawn from the fitted member population, with PMs scattered by their inflated errors about a known galaxy
PM: the quasar field alone ($A = 0$) or the field plus the $A = 1$ template. Over 30 realizations, the template fit returns
$A = 0.08 \pm 0.05$ when $A = 0$, and
$0.97 \pm 0.04$ when $A = 1$. The same test on all 423
fitted candidates, with the quality cut applied to the synthetic fits, gives $A = 0.09 \pm 0.04$ without a signal (with the
measurement covariance alone), so selecting the sample adds no significant bias. 
When using the color-conditioned foreground model, this bias vanishes ($A = 0.02 \pm 0.08$ for $A = 0$).
Differences between the foreground inside $\Rtt$ and in the annulus tend wo lower $A$: if we remove half of the faint ($G > 20$)
foreground stars inside $\Rtt$, as crowding would, $A$ would lower by $-0.15 \pm 0.07$, and injecting synthetic members into empty apertures matched to each galaxy in latitude and size, whose inner region and annulus are both real sky, gives $-0.25 \pm 0.13$. These effects have opposite signs to those of the excessive contamination by Milky Way stars, and are at most 0.25 in $A$, compared with $\sigma(A) = 0.33$. 


\item \textit{Injection.} To test whether the pipeline recovers a known shift of the member stars, we draw the members of each
galaxy from their membership probabilities, shift their PMs, and rerun the mixture fits. A shift of $(+50, -50)$\,\muasyr\ is recovered with a median response of 1.00 in both components.
Injecting the $A = 1$ template PM of each galaxy into its members and refitting the dipole gives a response of $1.023 \pm 0.002$: the pipeline over-responds by only 2.3\%, which is small compared with the statistical error of $A$.
\end{itemize}

All of these tests give $p > 0.05$; the smallest, $p = 0.06$, is for removing M82. Because the tests share the large uncertainties of the
measurement, they rule out systematics much larger than the our uncertainty, but not ones lower to it.

\subsection{Robustness to the analysis choices} \label{sec:robustness} \label{app:robust}

\begin{figure*}[t]
\centering
\includegraphics[width=0.92\textwidth]{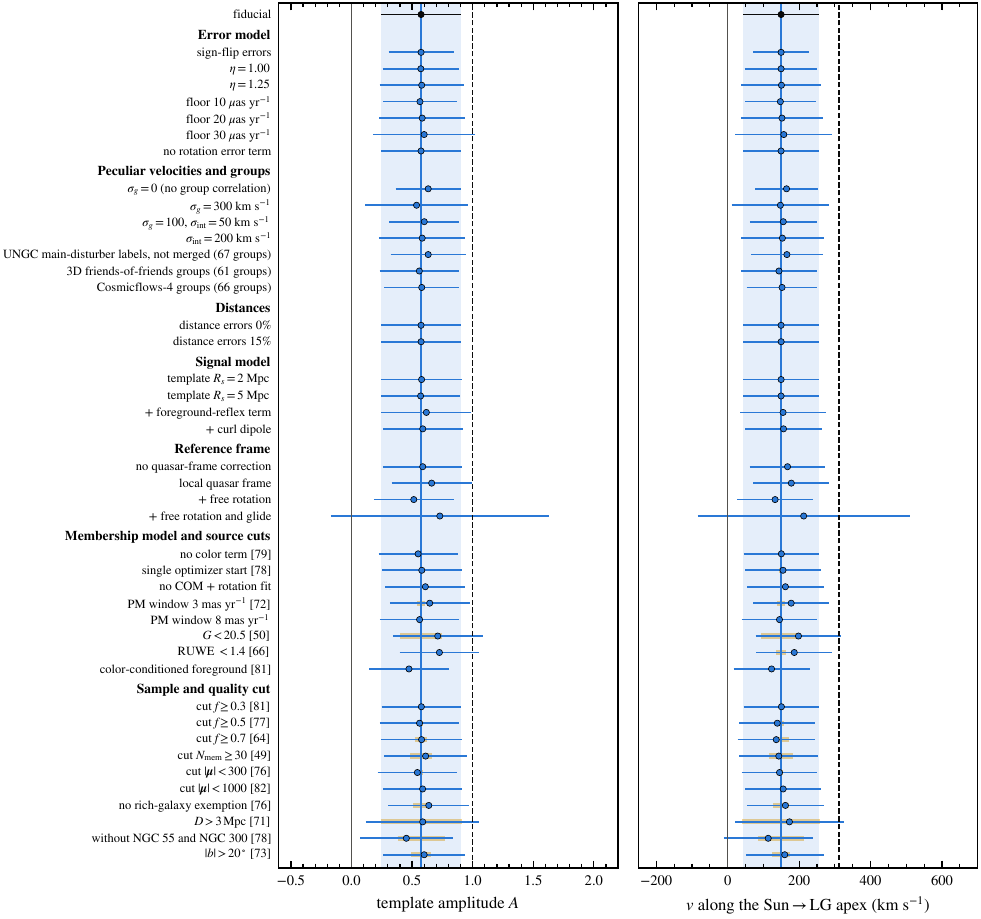}
\caption{Robustness of the result. Template amplitude $A$ (left) and the free-dipole velocity component along the
Sun$\rightarrow$Local Group apex (right) for the fiducial analysis (black), for the fiducial analysis with the sign-flip
errors, and for the 41 variants described in Section~\ref{sec:robustness}. Numbers in brackets are the numbers of galaxies where
they differ from 80. The blue band is the fiducial $\pm 1\sigma$; the yellow bars show the scatter expected about the fiducial
value for variants that use a subset of the galaxies, $(\sigma_{\rm var}^2 - \sigma_{\rm fid}^2)^{1/2}$. Dashed lines: the
expectations.
\label{fig:variants}}
\end{figure*}

Our result is not driven by any one analysis choice. We repeated the analysis 41 times, each time changing one choice (Figure~\ref{fig:variants}
and Table~\ref{tab:variants}): $A$ ranges from 0.45 to 0.73, and every variant changes it by less than half of that variant's own
uncertainty. The variants fall into seven categories:
\begin{itemize}
\item \emph{Error model:} a global error scaling $\eta = 1.00$ or 1.25 instead of the fitted 1.10; systematic floors of 10, 20, or
  30\,\muasyr; and no rotation term.
\item \emph{Peculiar velocities and groups:} $\sigma_g = 0$ (no correlation between galaxies) or 300\,\kms (strong correlation);
  $(\sigma_g, \sigma_{\rm int}) = (100, 50)$\,\kms; $\sigma_{\rm int} = 200$\,\kms; and three other group assignments. In the first, we use the UNGC main-disturber labels without merging (67 groups), which split physical groups (Section~\ref{sec:fit}). In the second, we form groups with a
  three-dimensional friends-of-friends algorithm with a linking length of 0.5\,Mpc, independent of the catalog labels
  (61 groups). In the third, we use the group catalog of Cosmicflows-4 \citep{tully2023} where it is available.
\item \emph{Distances:} distance errors of 0 or 15\%.
\item \emph{Signal model:} template smoothing scales $R_s = 2$ or 5\,Mpc, and the foreground-reflex and curl terms of
  Section~\ref{sec:null} added to the fit.
\item \emph{Reference frame:} no quasar-field correction; the mean PM of quasars 0.5--3$^\circ$ from each galaxy as a local frame
  instead of the global field; adding a rigid rotation, or a rotation and a glide, fitted on the galaxies themselves.
\item \emph{Membership model and source cuts:} no color term, a single optimizer start, or no rotation fits; a
  foreground PM distribution conditioned on color, with separate deconvolution fits in up to four $G_{\rm BP} - G_{\rm RP}$
  bins of the annulus, so that the PMs of halo and disk foreground stars can differ; PM windows of 3
  and 8\,\masyr\ instead of 5\,\masyr; and only sources with $G < 20.5$ or with a renormalized unit weight error
  RUWE $< 1.4$. Each of these reruns all 423 mixture fits and the quality cut.
\item \emph{Selection:} quality-cut thresholds $f \geq 0.3$, 0.5, or 0.7, $N_{\rm mem} \geq 30$, $|\vmu_{\rm g}| < 300$ or
  1000\,\muasyr, and no rich-galaxy exemption; and only galaxies at $D > 3$\,Mpc, at $|b| > 20^\circ$, or without NGC~55 and
  NGC~300.
\end{itemize}

The variants of the error model and of the peculiar velocities mainly change the uncertainty of $A$, which ranges from 0.27 to 0.42. 
The unmerged UNGC main-disturber labels give $A = 0.63 \pm 0.31$ ($2.0\sigma$), the friends-of-friends
grouping $0.56 \pm 0.33$ ($1.7\sigma$), and the Cosmicflows-4 groups $0.58 \pm 0.31$; the color-conditioned foreground model gives $0.47 \pm 0.33$ ($1.4\sigma$). Removing NGC~55 and NGC~300, which carry
26\% of the weight, gives $0.45 \pm 0.38$ ($1.2\sigma$). Fitting a rotation and a glide triples its error to 0.90, because a distance-independent glide is nearly degenerate with a $1/D$ dipole.

\startlongtable
\begin{deluxetable*}{lrcccc}
\tablecaption{Robustness of the result: the fiducial analysis and its variants. \label{tab:variants}}
\tablehead{\colhead{Variant} & \colhead{$N_{\rm gal}$} & \colhead{$A$} & \colhead{$\chi^2/\nu$} & \colhead{$v_\parallel$} & \colhead{$|\mathbf{v}|$, $(l, b)$} \\ \colhead{} & \colhead{} & \colhead{} & \colhead{} & \colhead{(\kms)} & \colhead{(\kms, deg)}}
\startdata
fiducial & 80 & $0.57 \pm 0.33$ & 0.98 & $+149 \pm 106$ & 261, $(100, -61)$ \\
\multicolumn{6}{l}{\textit{Error model}} \\
sign-flip errors & 80 & $0.57 \pm 0.27$ & 0.98 & $+149 \pm 78$ & 261, $(100, -61)$ \\
$\eta = 1.00$ & 80 & $0.57 \pm 0.32$ & 1.15 & $+149 \pm 102$ & 264, $(102, -61)$ \\
$\eta = 1.25$ & 80 & $0.58 \pm 0.35$ & 0.78 & $+150 \pm 112$ & 258, $(97, -60)$ \\
floor 10 $\mu$as yr$^{-1}$ & 80 & $0.57 \pm 0.30$ & 1.03 & $+147 \pm 99$ & 251, $(101, -60)$ \\
floor 20 $\mu$as yr$^{-1}$ & 80 & $0.58 \pm 0.36$ & 0.92 & $+152 \pm 115$ & 272, $(100, -62)$ \\
floor 30 $\mu$as yr$^{-1}$ & 80 & $0.60 \pm 0.42$ & 0.81 & $+157 \pm 135$ & 291, $(103, -63)$ \\
no rotation error term & 80 & $0.57 \pm 0.33$ & 0.98 & $+149 \pm 106$ & 261, $(100, -61)$ \\
\multicolumn{6}{l}{\textit{Peculiar velocities and groups}} \\
$\sigma_g = 0$ (no group correlation) & 80 & $0.63 \pm 0.27$ & 1.00 & $+165 \pm 87$ & 277, $(88, -58)$ \\
$\sigma_g = 300$ km s$^{-1}$ & 80 & $0.54 \pm 0.42$ & 0.93 & $+147 \pm 136$ & 254, $(120, -59)$ \\
$\sigma_g = 100$, $\sigma_{\rm int} = 50$ km s$^{-1}$ & 80 & $0.60 \pm 0.29$ & 1.00 & $+156 \pm 94$ & 264, $(92, -59)$ \\
$\sigma_{\rm int} = 200$ km s$^{-1}$ & 80 & $0.58 \pm 0.36$ & 0.95 & $+153 \pm 115$ & 274, $(105, -62)$ \\
UNGC main-disturber labels, not merged (67 groups) & 80 & $0.63 \pm 0.31$ & 0.98 & $+166 \pm 100$ & 274, $(97, -58)$ \\
3D friends-of-friends groups (61 groups) & 80 & $0.56 \pm 0.33$ & 0.98 & $+143 \pm 105$ & 269, $(96, -63)$ \\
Cosmicflows-4 groups (66 groups) & 80 & $0.58 \pm 0.31$ & 0.98 & $+152 \pm 99$ & 267, $(94, -60)$ \\
\multicolumn{6}{l}{\textit{Distances}} \\
distance errors 0\% & 80 & $0.57 \pm 0.33$ & 0.98 & $+149 \pm 106$ & 261, $(100, -61)$ \\
distance errors 15\% & 80 & $0.57 \pm 0.33$ & 0.97 & $+150 \pm 107$ & 262, $(101, -61)$ \\
\multicolumn{6}{l}{\textit{Signal model}} \\
template $R_s = 2$ Mpc & 80 & $0.58 \pm 0.33$ & 0.98 & $+149 \pm 106$ & 261, $(100, -61)$ \\
template $R_s = 5$ Mpc & 80 & $0.57 \pm 0.32$ & 0.98 & $+149 \pm 106$ & 261, $(100, -61)$ \\
+ foreground-reflex term & 80 & $0.62 \pm 0.37$ & 0.98 & $+155 \pm 119$ & 264, $(98, -60)$ \\
+ curl dipole & 80 & $0.59 \pm 0.33$ & 0.97 & $+156 \pm 106$ & 252, $(106, -58)$ \\
\multicolumn{6}{l}{\textit{Reference frame}} \\
no quasar-frame correction & 80 & $0.59 \pm 0.33$ & 0.99 & $+168 \pm 106$ & 281, $(135, -54)$ \\
local quasar frame & 80 & $0.66 \pm 0.33$ & 0.98 & $+178 \pm 106$ & 264, $(99, -53)$ \\
+ free rotation & 80 & $0.51 \pm 0.33$ & 0.96 & $+133 \pm 106$ & 243, $(102, -63)$ \\
+ free rotation and glide & 80 & $0.73 \pm 0.90$ & 0.97 & $+213 \pm 296$ & 449, $(49, -41)$ \\
\multicolumn{6}{l}{\textit{Membership model and source cuts}} \\
no color term & 79 & $0.55 \pm 0.33$ & 0.94 & $+150 \pm 105$ & 225, $(109, -54)$ \\
single optimizer start & 78 & $0.58 \pm 0.33$ & 0.99 & $+155 \pm 106$ & 245, $(102, -57)$ \\
no COM + rotation fit & 80 & $0.61 \pm 0.33$ & 0.96 & $+162 \pm 107$ & 261, $(102, -58)$ \\
PM window 3 mas yr$^{-1}$ & 72 & $0.65 \pm 0.33$ & 0.86 & $+178 \pm 107$ & 257, $(102, -52)$ \\
PM window 8 mas yr$^{-1}$ & 80 & $0.56 \pm 0.33$ & 0.98 & $+145 \pm 106$ & 262, $(100, -62)$ \\
$G < 20.5$ & 50 & $0.71 \pm 0.37$ & 0.78 & $+198 \pm 120$ & 253, $(89, -41)$ \\
RUWE $< 1.4$ & 66 & $0.73 \pm 0.33$ & 0.92 & $+186 \pm 107$ & 312, $(92, -58)$ \\
color-conditioned foreground & 81 & $0.47 \pm 0.33$ & 0.96 & $+123 \pm 106$ & 220, $(97, -62)$ \\
\multicolumn{6}{l}{\textit{Sample and quality cut}} \\
cut $f \geq 0.3$ & 81 & $0.58 \pm 0.33$ & 0.97 & $+150 \pm 106$ & 262, $(100, -61)$ \\
cut $f \geq 0.5$ & 77 & $0.56 \pm 0.33$ & 0.99 & $+139 \pm 106$ & 291, $(96, -67)$ \\
cut $f \geq 0.7$ & 64 & $0.58 \pm 0.33$ & 1.04 & $+136 \pm 108$ & 313, $(87, -69)$ \\
cut $N_{\rm mem} \geq 30$ & 49 & $0.61 \pm 0.34$ & 0.93 & $+143 \pm 111$ & 311, $(78, -65)$ \\
cut $|\boldsymbol{\mu}| < 300$ & 76 & $0.54 \pm 0.33$ & 0.86 & $+145 \pm 106$ & 236, $(103, -58)$ \\
cut $|\boldsymbol{\mu}| < 1000$ & 82 & $0.59 \pm 0.33$ & 1.10 & $+155 \pm 106$ & 258, $(101, -59)$ \\
no rich-galaxy exemption & 76 & $0.64 \pm 0.33$ & 1.00 & $+162 \pm 108$ & 302, $(82, -61)$ \\
$D > 3\,$Mpc & 71 & $0.59 \pm 0.47$ & 1.01 & $+173 \pm 152$ & 273, $(139, -48)$ \\
without NGC 55 and NGC 300 & 78 & $0.45 \pm 0.38$ & 0.99 & $+113 \pm 124$ & 246, $(119, -68)$ \\
$|b| > 20^\circ$ & 73 & $0.60 \pm 0.34$ & 1.01 & $+160 \pm 109$ & 256, $(84, -54)$
\enddata
\tablecomments{$A$: local-flow template amplitude (expected 1), with the $\chi^2/\nu$ of the template fit. $v_\parallel$ and $|\mathbf{v}|$, $(l, b)$: free-dipole fit, its component along the Sun$\rightarrow$Local Group apex $(106^\circ, -6^\circ)$ (expected 311\,\kms) and its size and direction. Errors are GLS except in the sign-flip row. Numbers of galaxies other than 80 come from changes of the membership model, the source cuts, or the sample.}
\end{deluxetable*}

\subsection{Prospects for \gdr{5}} \label{sec:dr5sub} \label{sec:dr5}
The current measurement is limited by the PM errors of the resolved stars: for most galaxies the statistical error of the galaxy PM is several times both the systematic floor and the expected signal. \gdr{5}, with a 10.5-yr baseline, will reduce these errors by a factor of 0.38 for the same stars, assuming $\sigma \propto T^{-1.5}$. 
Scaling only the statistical errors of the same 80 galaxies, we forecast $\sigma(A) = 0.24$ ($4.2\sigma$ for $A = 1$), or $\sigma(A) = 0.20$ if the systematic floor also scales.  The forecast posterior, shown in Figure~\ref{fig:corner}, would exclude $\vv = 0$ at $3.5\sigma$ for the expected dipole. Further gains could come from better control of the systematics and from more galaxies. 


\section{Conclusions} \label{sec:conclusions}

We have found tentative evidence for the secular parallax of the Local Volume, the apparent drift of nearby galaxies caused by the Sun's own
motion, from the resolved stars of 80 galaxies at 1.96--11.1\,Mpc in \gdr{4}. To our knowledge, this is the first tentative evidence for secular parallax beyond the Local Group, whose own members owe much of their measured PMs to the same reflex of the
Sun's motion. The key step was to use each galaxy's brightest resolved stars, rather than its nucleus, as
astrometric tracers, and to separate them from the Milky Way foreground with a per-galaxy mixture model. On M31, IC~10, and M33 this approach reproduces the HST, VLBA, and supergiant PMs within their errors and our 15\,\muasyr\
systematic floor, with two exceptions: the VLBA PM of M33, 28\,\muasyr\ away, from which all \textit{Gaia}-based values
differ, and the full-sample \gdr{4} PM of M31 of \citet{gaiadr4mc}, 47\,\muasyr\ away, which is likely affected by Milky Way
foreground stars \citep{wu2026}.

The drift is consistent with that expected if the Sun's velocity relative to the Local Volume is close to its velocity relative to
the Local Group. Relative to a linear-theory local-flow template we find $A = 0.57 \pm 0.33$, $1.7\sigma$ from zero, and a free fit gives 261\,\kms\ toward $(100^\circ, -61^\circ)$, consistent with the expected
311\,\kms\ toward $(106^\circ, -5^\circ)$. At 95\% confidence, the secular-parallax amplitude is below 110\,\muasyr\,Mpc, about
30 times below the previous limit from \gdr{2}. The result passes all our validation tests and is stable under 41 variations of the analysis. We
read it as a geometric measurement of our motion through the Local Volume and, at its present precision, as a proof of concept of the technique. The amplitude below unity and the offset of the dipole apex from the expected one may be a statistical fluctuation or a hint of coherent motions in the Local Volume that linear theory does not capture.

Three caveats apply to our results. First, we do not measure the Sun's velocity relative to the CMB, which would require galaxies beyond $\sim$100\,Mpc.
Second, the analysis was not blinded: the pipeline was developed on the same \gdr{4} data, although each
change was motivated by failed fits, $\chi^2$, or the validation tests rather than by the amplitude. Third, our result relies on
the quasar-based reference frame: if a rotation and a glide are instead fitted on the galaxies themselves, we find $A = 0.73 \pm 0.90$, which no longer constrains the signal.

The measurement is limited by the PM errors of the resolved stars rather than by their number: \gdr{5} will reduce their PM errors by a factor of 0.38. With its 10.5-yr baseline, we expect to measure the Local Volume dipole at $\approx$4$\sigma$ with the same galaxies and to test the local flow by comparing nearer and farther galaxies. Deeper astrometry of resolved stars over longer baselines, for example with
Euclid, Roman, and Rubin \citep{croft2021}, could then carry this technique to larger distances, toward the cosmological secular parallax.

\begin{acknowledgments}

This work benefited from the Gaia DR4 $\times$ Agentic AI Hackathon, hosted by KIPAC and Stanford University’s Center for Decoding the Universe (December 2–4, 2026), as part of the 2026 Gaia Relay. We thank the organizers and participants for their curiosity, openness, ideas, and spirit of discovery in exploring our galaxy and beyond, and the ways to do so in the age of AI.

This work used computing resources and data services provided by the Flatiron Institute, including the Gaia DR4 mirror and computing infrastructure supported by the Scientific Computing Core at the Flatiron Institute, a division of the Simons Foundation.

We thank Maya Redden, Viraj Manwadkar, and Christian Aganze for helpful discussions.
Special thanks to Ani Chiti and Marcelo Alvarez for transferring the \gdr{4} dataset to the Sherlock cluster.
This work has made use of data from the European Space Agency (ESA) mission \textit{Gaia} (\url{https://www.cosmos.esa.int/gaia}), processed by the \textit{Gaia} Data Processing and Analysis Consortium (DPAC, \url{https://www.cosmos.esa.int/web/gaia/dpac/consortium}). Funding for the DPAC has been provided by national institutions, in particular the institutions
participating in the \textit{Gaia} Multilateral Agreement.
This research used the Updated Nearby Galaxy Catalog, the
Local Volume Database, Cosmicflows-4, HyperLEDA, and the VizieR service.
The Digitized Sky Surveys were produced at the Space
Telescope Science Institute under U.S. Government grant NAG W-2166; the images of these surveys are based on photographic
data obtained using the Oschin Schmidt Telescope on Palomar Mountain and the UK Schmidt Telescope, and the plates were
processed into the present compressed digital form with the permission of these institutions. This research has made use
of the hips2fits service of the Centre de Donn\'ees astronomiques de Strasbourg (CDS). Computations were performed on the
Sherlock cluster of Stanford University; we thank the Stanford Research Computing Center for its support.
\end{acknowledgments}

\facilities{Gaia}

\software{NumPy \citep{harris2020}, SciPy \citep{virtanen2020}, pandas \citep{mckinney2010}, Matplotlib \citep{hunter2007},
Astropy \citep{astropy2022}, PyArrow, Pillow}

\section*{AI disclosure statement}
We used a large language model (primarily Claude Opus 5.5, Anthropic; additional reviewing was done with Fable 5.2, ChatGPT, and Valency) to assist with writing and debugging analysis and plotting code, with
literature searches, and with drafting and editing parts of the text. We directed all analysis choices, reviewed and
verified all code, results, references, and text, and take full responsibility for the content of this article.

\appendix

\section{The galaxies of the dipole sample} \label{app:galaxies}

Table~\ref{tab:galaxies} lists the 80 galaxies with their mixture-model results and frame-corrected PMs. A
machine-readable version at full precision, including the error correlations, the subtracted quasar field, and the
rotation fits, and the member-star catalog (the \gdr{4} source identifier, galaxy, position, photometry, and membership
probability of all 20,583 selected sources inside $\Rtt$) are available at \url{https://github.com/ztq1996/secular_parallax_public}.

\startlongtable
\begin{deluxetable*}{lrrrrrrrrrrl}
\tablecaption{The 80 galaxies of the dipole sample. \label{tab:galaxies}}
\tablehead{\colhead{Galaxy} & \colhead{$l$} & \colhead{$b$} & \colhead{$D$} & \colhead{$R_{26}$} & \colhead{$N_{\rm in}$} & \colhead{$N_{\rm mem}$} & \colhead{$f$} & \colhead{$s$} & \colhead{$\mu_{\alpha*}$} & \colhead{$\mu_\delta$} & \colhead{Group} \\ \colhead{} & \colhead{(deg)} & \colhead{(deg)} & \colhead{(Mpc)} & \colhead{($'$)} & \colhead{} & \colhead{} & \colhead{} & \colhead{} & \colhead{(\muasyr)} & \colhead{(\muasyr)} & \colhead{}}
\startdata
IC 5152$^\dagger$ & 343.9 & -50.2 & 1.96 & 3.5 & 238 & 227 & 0.95 & 1.86 & $+15 \pm 18$ & $+9 \pm 23$ & IC 5152 \\
NGC 300$^\dagger$ & 299.2 & -79.4 & 2.09 & 12.8 & 1524 & 1458 & 0.96 & 1.53 & $+16 \pm 7$ & $-18 \pm 6$ & NGC 55 \\
NGC 55$^\dagger$ & 332.7 & -75.7 & 2.11 & 18.6 & 2089 & 1951 & 0.93 & 1.80 & $+22 \pm 9$ & $-33 \pm 7$ & NGC 55 \\
GR 8 & 310.7 & +77.0 & 2.19 & 0.8 & 14 & 14 & 0.97 & 1.48 & $-12 \pm 75$ & $-23 \pm 51$ & GR 8 \\
UGCA 438 & 11.9 & -70.9 & 2.22 & 1.1 & 32 & 31 & 0.98 & 1.30 & $-72 \pm 74$ & $-8 \pm 63$ & UGCA 438 \\
IC 4662 & 328.5 & -17.8 & 2.55 & 1.4 & 127 & 109 & 0.86 & 2.93 & $-92 \pm 44$ & $+40 \pm 48$ & IC 4662 \\
DDO 190 & 82.0 & +64.5 & 2.83 & 1.2 & 20 & 19 & 0.97 & 1.95 & $-80 \pm 74$ & $+44 \pm 82$ & DDO 190 \\
NGC 4214$^\dagger$ & 160.3 & +78.1 & 2.88 & 4.3 & 306 & 299 & 0.98 & 1.82 & $-21 \pm 29$ & $+13 \pm 22$ & NGC 4214 \\
NGC 4163 & 163.2 & +77.7 & 2.99 & 1.1 & 15 & 14 & 0.96 & 1.35 & $+74 \pm 96$ & $-183 \pm 93$ & NGC 4214 \\
ESO 383-087 & 315.8 & +25.4 & 3.19 & 2.8 & 54 & 31 & 0.57 & 1.11 & $+22 \pm 49$ & $+19 \pm 40$ & Cen A \\
NGC 2403$^\dagger$ & 150.6 & +29.2 & 3.19 & 14.1 & 1243 & 907 & 0.73 & 2.06 & $+19 \pm 9$ & $-11 \pm 13$ & NGC 2403 \\
IC 342$^\dagger$ & 138.2 & +10.6 & 3.28 & 10.7 & 1996 & 373 & 0.19 & 1.84 & $-11 \pm 13$ & $+33 \pm 16$ & IC 342 \\
NGC 2366 & 146.4 & +28.5 & 3.28 & 3.6 & 113 & 89 & 0.79 & 1.56 & $+30 \pm 28$ & $-46 \pm 41$ & NGC 2403 \\
NGC 5253 & 314.9 & +30.1 & 3.44 & 3.5 & 106 & 79 & 0.74 & 1.69 & $+89 \pm 62$ & $-14 \pm 59$ & Cen A \\
NGC 4945 & 305.3 & +13.3 & 3.47 & 14.1 & 1839 & 111 & 0.06 & 1.33 & $+6 \pm 43$ & $+55 \pm 46$ & Cen A \\
Holm II & 144.3 & +32.7 & 3.47 & 4.5 & 129 & 104 & 0.81 & 1.35 & $-24 \pm 22$ & $-78 \pm 32$ & M81 \\
M82 & 141.4 & +40.6 & 3.61 & 5.7 & 91 & 67 & 0.74 & 1.57 & $+134 \pm 82$ & $-277 \pm 87$ & M81 \\
NGC 7793$^\dagger$ & 4.5 & -77.2 & 3.63 & 7.1 & 366 & 338 & 0.92 & 1.53 & $+13 \pm 23$ & $+10 \pm 17$ & NGC 253 \\
NGC 2976 & 143.9 & +40.9 & 3.66 & 2.9 & 70 & 64 & 0.91 & 1.94 & $+150 \pm 53$ & $+136 \pm 61$ & M81 \\
Cen A$^\dagger$ & 309.5 & +19.4 & 3.68 & 17.3 & 2014 & 600 & 0.30 & 1.20 & $+6 \pm 17$ & $-12 \pm 16$ & Cen A \\
NGC 253$^\dagger$ & 97.4 & -88.0 & 3.70 & 18.6 & 832 & 689 & 0.83 & 1.73 & $+17 \pm 21$ & $+21 \pm 19$ & NGC 253 \\
M81$^\dagger$ & 142.1 & +40.9 & 3.70 & 14.1 & 519 & 474 & 0.91 & 1.46 & $-0 \pm 12$ & $-35 \pm 14$ & M81 \\
NGC 247$^\dagger$ & 113.9 & -83.6 & 3.72 & 12.6 & 343 & 264 & 0.77 & 1.30 & $+15 \pm 20$ & $-12 \pm 16$ & NGC 253 \\
ESO 324-024 & 310.2 & +20.9 & 3.78 & 1.7 & 24 & 10 & 0.43 & 1.17 & $+47 \pm 98$ & $-36 \pm 99$ & Cen A \\
NGC 3077 & 141.9 & +41.7 & 3.85 & 3.2 & 21 & 17 & 0.80 & 2.42 & $-46 \pm 152$ & $+129 \pm 147$ & NGC 3077 \\
IC 2574 & 140.2 & +43.6 & 3.93 & 6.6 & 158 & 135 & 0.85 & 1.49 & $+17 \pm 26$ & $-18 \pm 27$ & M81 \\
NGC 625 & 273.7 & -73.1 & 4.02 & 3.5 & 27 & 23 & 0.85 & 2.55 & $+59 \pm 135$ & $+28 \pm 155$ & NGC 625 \\
NGC 4449$^\dagger$ & 136.9 & +72.4 & 4.27 & 3.4 & 358 & 354 & 0.99 & 2.41 & $+35 \pm 37$ & $-27 \pm 38$ & NGC 4736 \\
NGC 1313$^\dagger$ & 283.4 & -44.6 & 4.31 & 6.3 & 348 & 313 & 0.90 & 1.99 & $-16 \pm 31$ & $-34 \pm 29$ & NGC 1313 \\
NGC 4244 & 154.6 & +77.2 & 4.31 & 9.8 & 115 & 77 & 0.67 & 1.48 & $-74 \pm 55$ & $+2 \pm 37$ & NGC 4736 \\
IC 4182 & 107.7 & +79.1 & 4.35 & 3.3 & 36 & 33 & 0.91 & 1.48 & $+39 \pm 69$ & $-15 \pm 68$ & NGC 4736 \\
NGC 4736 & 123.4 & +76.0 & 4.41 & 7.6 & 216 & 191 & 0.88 & 2.18 & $-93 \pm 57$ & $-13 \pm 46$ & NGC 4736 \\
NGC 4826 & 315.7 & +84.4 & 4.41 & 6.9 & 75 & 54 & 0.72 & 2.43 & $+59 \pm 131$ & $-54 \pm 95$ & NGC 4826 \\
NGC 4236 & 127.4 & +47.4 & 4.41 & 10.9 & 183 & 114 & 0.62 & 1.33 & $+4 \pm 26$ & $-38 \pm 24$ & NGC 4236 \\
ESO 245-005 & 273.1 & -70.3 & 4.57 & 1.9 & 19 & 17 & 0.91 & 1.17 & $-210 \pm 59$ & $+26 \pm 62$ & ESO 245-005 \\
IC 3687 & 132.0 & +78.5 & 4.57 & 2.6 & 17 & 14 & 0.82 & 1.15 & $+124 \pm 70$ & $+80 \pm 67$ & NGC 4736 \\
NGC 5204 & 113.5 & +58.0 & 4.59 & 2.6 & 52 & 48 & 0.92 & 1.31 & $-42 \pm 41$ & $-37 \pm 40$ & NGC 5204 \\
UGC 6456 & 127.8 & +37.3 & 4.63 & 0.7 & 13 & 13 & 0.96 & 1.23 & $-23 \pm 90$ & $-55 \pm 83$ & UGC 6456 \\
NGC 4395 & 162.1 & +81.5 & 4.76 & 6.6 & 168 & 151 & 0.90 & 1.74 & $-28 \pm 40$ & $-11 \pm 28$ & NGC 4736 \\
M83$^\dagger$ & 314.6 & +32.0 & 4.90 & 9.3 & 1079 & 928 & 0.86 & 1.43 & $+32 \pm 16$ & $+14 \pm 14$ & M83 \\
NGC 5408 & 317.2 & +19.5 & 5.32 & 1.4 & 46 & 34 & 0.74 & 1.43 & $+98 \pm 99$ & $-56 \pm 94$ & NGC 5408 \\
NGC 784 & 140.9 & -31.6 & 5.37 & 3.3 & 32 & 20 & 0.62 & 1.55 & $+27 \pm 114$ & $+30 \pm 96$ & NGC 784 \\
NGC 4656 & 140.3 & +84.7 & 5.40 & 6.4 & 52 & 41 & 0.78 & 1.91 & $-62 \pm 69$ & $-118 \pm 63$ & NGC 4656 \\
NGC 5068 & 311.5 & +41.4 & 5.45 & 5.0 & 126 & 99 & 0.78 & 1.24 & $+10 \pm 43$ & $+45 \pm 40$ & NGC 5068 \\
IC 5052 & 325.2 & -35.8 & 5.50 & 4.1 & 45 & 21 & 0.47 & 1.17 & $+111 \pm 95$ & $-81 \pm 108$ & IC 5052 \\
NGC 1311 & 265.3 & -52.7 & 5.55 & 2.3 & 18 & 15 & 0.84 & 1.35 & $+63 \pm 148$ & $+131 \pm 143$ & NGC 1311 \\
NGC 4605 & 125.3 & +55.5 & 5.55 & 3.1 & 64 & 60 & 0.94 & 2.37 & $-19 \pm 81$ & $+172 \pm 78$ & NGC 4605 \\
NGC 5585 & 101.0 & +56.5 & 5.70 & 2.9 & 21 & 17 & 0.79 & 1.30 & $-6 \pm 74$ & $-44 \pm 67$ & NGC 5585 \\
ESO 154-023 & 271.8 & -54.3 & 5.86 & 4.2 & 27 & 17 & 0.63 & 0.94 & $-110 \pm 42$ & $-30 \pm 46$ & ESO 154-023 \\
ESO 272-025 & 323.0 & +13.8 & 5.88 & 0.8 & 19 & 10 & 0.54 & 2.58 & $+31 \pm 202$ & $-3 \pm 174$ & ESO 272-025 \\
NGC 6946 & 95.7 & +11.7 & 5.89 & 7.4 & 917 & 130 & 0.14 & 1.96 & $-15 \pm 64$ & $+51 \pm 69$ & NGC 6946 \\
NGC 6503 & 100.6 & +30.6 & 6.25 & 3.5 & 58 & 36 & 0.62 & 1.92 & $-27 \pm 121$ & $+34 \pm 116$ & NGC 6503 \\
NGC 3621 & 281.2 & +26.1 & 6.64 & 6.2 & 172 & 83 & 0.48 & 1.31 & $-25 \pm 42$ & $-63 \pm 41$ & NGC 3621 \\
NGC 45 & 55.9 & -80.7 & 6.64 & 4.3 & 38 & 27 & 0.71 & 1.23 & $-87 \pm 88$ & $+20 \pm 75$ & NGC 45 \\
M101$^\dagger$ & 102.0 & +59.8 & 6.95 & 15.1 & 558 & 515 & 0.92 & 1.99 & $-32 \pm 27$ & $-34 \pm 26$ & M101 \\
NGC 672 & 138.0 & -33.8 & 7.18 & 3.6 & 26 & 17 & 0.66 & 1.32 & $-165 \pm 174$ & $-62 \pm 208$ & NGC 672 \\
DDO 161 & 307.0 & +45.4 & 7.30 & 4.0 & 30 & 18 & 0.59 & 1.84 & $+8 \pm 142$ & $+4 \pm 145$ & DDO 161 \\
NGC 4631 & 142.8 & +84.2 & 7.35 & 8.3 & 73 & 68 & 0.93 & 1.43 & $-29 \pm 96$ & $+25 \pm 68$ & NGC 4631 \\
NGC 4258 & 138.3 & +68.8 & 7.66 & 9.3 & 97 & 82 & 0.84 & 2.52 & $-2 \pm 69$ & $+70 \pm 91$ & NGC 4258 \\
IC 5332 & 359.4 & -71.4 & 7.80 & 4.2 & 29 & 21 & 0.72 & 0.96 & $+32 \pm 81$ & $-32 \pm 62$ & IC 5332 \\
NGC 7713 & 353.8 & -70.9 & 7.80 & 3.4 & 23 & 17 & 0.75 & 0.99 & $+48 \pm 69$ & $+11 \pm 60$ & IC 5332 \\
NGC 1156 & 156.3 & -29.2 & 7.80 & 1.7 & 16 & 12 & 0.75 & 2.32 & $+410 \pm 225$ & $+230 \pm 152$ & NGC 1156 \\
NGC 3239 & 221.6 & +54.8 & 7.90 & 2.5 & 27 & 24 & 0.87 & 1.93 & $-281 \pm 205$ & $+119 \pm 135$ & NGC 3239 \\
NGC 3627 & 242.0 & +64.4 & 8.32 & 5.1 & 91 & 73 & 0.80 & 1.93 & $+100 \pm 117$ & $+149 \pm 107$ & NGC 3627 \\
NGC 5194$^\dagger$ & 104.9 & +68.5 & 8.40 & 7.9 & 277 & 257 & 0.93 & 2.18 & $-70 \pm 95$ & $-31 \pm 62$ & NGC 5194 \\
PGC 16779 & 241.2 & -35.9 & 8.61 & 4.3 & 35 & 18 & 0.52 & 1.66 & $+48 \pm 102$ & $-33 \pm 118$ & PGC 16779 \\
NGC 2903 & 208.7 & +44.5 & 8.87 & 6.3 & 92 & 67 & 0.73 & 2.32 & $-81 \pm 103$ & $+53 \pm 75$ & NGC 2903 \\
NGC 4559 & 198.4 & +86.5 & 8.91 & 5.5 & 54 & 41 & 0.76 & 1.69 & $-59 \pm 83$ & $-42 \pm 74$ & NGC 4559 \\
NGC 5055 & 106.0 & +74.3 & 9.04 & 8.1 & 85 & 62 & 0.73 & 1.90 & $+16 \pm 43$ & $-28 \pm 65$ & NGC 5055 \\
NGC 1291 & 247.5 & -57.0 & 9.08 & 7.2 & 44 & 23 & 0.53 & 1.00 & $+87 \pm 50$ & $-6 \pm 54$ & NGC 1291 \\
M104 & 298.5 & +51.1 & 9.55 & 5.9 & 120 & 101 & 0.84 & 1.12 & $+80 \pm 58$ & $+61 \pm 50$ & M104 \\
NGC 3115 & 247.8 & +36.8 & 9.68 & 4.3 & 44 & 30 & 0.69 & 1.14 & $+114 \pm 101$ & $-166 \pm 103$ & NGC 3115 \\
NGC 3344 & 210.0 & +61.3 & 9.82 & 3.8 & 28 & 22 & 0.80 & 1.21 & $+29 \pm 131$ & $-238 \pm 120$ & NGC 3344 \\
NGC 3556 & 148.3 & +56.3 & 9.90 & 2.5 & 27 & 24 & 0.91 & 2.26 & $+183 \pm 129$ & $+301 \pm 140$ & NGC 3556 \\
NGC 3351 & 234.0 & +56.4 & 9.95 & 3.6 & 23 & 18 & 0.78 & 1.12 & $-26 \pm 76$ & $-89 \pm 59$ & NGC 3368 \\
NGC 628 & 138.6 & -45.7 & 10.19 & 5.6 & 62 & 49 & 0.79 & 1.34 & $+63 \pm 78$ & $+3 \pm 76$ & NGC 628 \\
NGC 3368 & 234.4 & +57.0 & 10.42 & 4.5 & 16 & 10 & 0.65 & 1.35 & $+25 \pm 287$ & $-192 \pm 195$ & NGC 3368 \\
NGC 3377 & 231.2 & +58.3 & 10.42 & 2.6 & 16 & 14 & 0.87 & 1.08 & $-110 \pm 137$ & $+64 \pm 97$ & NGC 3379 \\
NGC 3521 & 255.5 & +52.8 & 10.70 & 5.5 & 41 & 26 & 0.62 & 1.59 & $-38 \pm 114$ & $-99 \pm 77$ & NGC 3521 \\
NGC 3184 & 178.3 & +55.6 & 11.12 & 3.7 & 25 & 20 & 0.78 & 1.76 & $+30 \pm 195$ & $-110 \pm 197$ & NGC 3184
\enddata
\tablecomments{$R_{26}$: adopted optical radius. $N_{\rm in}$: selected \gdr{4} sources inside $R_{26}$; $N_{\rm mem} = f N_{\rm in}$; $f$, $s$: member fraction and error inflation of the mixture fit. PMs have the Gaia-CRF4 quasar field subtracted; errors are statistical (Hessian of the mixture likelihood, or of the COM + rotation fit for galaxies marked $\dagger$) times $\eta = 1.10$, without the 15\,\muasyr\ floor and the other terms of Equation~(\ref{eq:cov}). Group: the main-disturber group used for the peculiar-velocity covariance, named after its most luminous member (Section~\ref{sec:fit}). $N_{\rm mem}$ is rounded; the unrounded total is 13,041.}
\end{deluxetable*}

\clearpage
\bibliography{apj/main}{}
\bibliographystyle{aasjournalv7.1}

\end{document}